\pdfoutput=1
\documentclass[11pt]{article}
\usepackage[switch]{lineno}

\usepackage[letterpaper,margin=1in]{geometry}
\usepackage{microtype}
\usepackage{authblk}

\usepackage[super,comma,sort&compress]{natbib}

\usepackage{graphicx}%
\usepackage{multirow}%
\usepackage{amsmath,amssymb,amsfonts}%
\usepackage{amsthm}%
\usepackage{mathrsfs}%
\usepackage[title]{appendix}%
\usepackage{textcomp}%
\usepackage{manyfoot}%
\usepackage{algorithm}%
\usepackage{algorithmicx}%
\usepackage{algpseudocode}%
\usepackage{listings}%
\usepackage{siunitx}
\usepackage[dvipsnames]{xcolor}
\usepackage{todonotes}
\usepackage{dcolumn}
\usepackage{upgreek}
\usepackage{booktabs}
\usepackage{subcaption}   %
\usepackage{lipsum}
\usepackage[percent]{overpic}
\usepackage[normalem]{ulem}
\usepackage{pdfpages}
\usepackage{hyperref}
\hypersetup{hidelinks}%

\graphicspath{{./Figures/}}

\newcommand{\rhoxy}{\rho_{xy}}
\newcommand{\rhoxx}{\rho_{xx}}

\newcommand{\rhoTHE}{\rho_{\mathrm{THE}}}

\newcommand{\Ms}{\ensuremath{M_{\mathrm{s}}}}

\newcommand{\Rs}{R_{\mathrm{s}}}
\newcommand{\muo}{\mu_{0}}
\newcommand{\Beff}{B_{\mathrm{em}}}

\newcommand{\etal}{\emph{et\,al.}}

\DeclareSIUnit{\torr}{torr}
\DeclareSIUnit\angstrom{\text {Å}}
\DeclareSIUnit\ions{ions}

\newcommand*{\fref}[2][]{\hyperref[{#2}]{Fig.~\ref*{#2}#1}}
\newcommand*{\Fref}[2][]{\hyperref[{#2}]{Figure~\ref*{#2}#1}}
\newcommand*{\tref}[1]{\hyperref[{#1}]{Table~\ref*{#1}}}

\title{Dynamics of topological spin textures in disordered FeGe thin films}

\author[1]{Chaman Gupta}
\author[2]{Joss Ayres-Sims}
\author[3]{Rebeca M. Gurrola}
\author[4]{Hanjong Paik}
\author[5]{Yongqiang Wang}
\author[3]{Tzu-Ming Lu}
\author[6,*]{Serena Eley}

\affil[1]{Department of Materials Science and Engineering, University of Washington, Seattle, WA 98195, USA}
\affil[2]{Department of Physics, University of Washington, Seattle, WA 98195, USA}
\affil[3]{Center for Integrated Nanotechnologies, Sandia National Laboratories, Albuquerque, NM 87123, USA}
\affil[4]{School of Electrical and Computer Engineering, University of Oklahoma, Norman, OK 73019, USA}
\affil[5]{Center for Integrated Nanotechnologies, Los Alamos National Laboratory, Los Alamos, NM 87545, USA}
\affil[6]{Department of Electrical and Computer Engineering, University of Washington, Seattle, WA 98195, USA}
\affil[*]{Corresponding author: \href{mailto:serename@uw.edu}{serename@uw.edu}}
\date{}

\begin{document}
\maketitle

\begin{abstract}
Material disorder influences the formation and dynamics of topological spin textures. This influence is particularly interesting for skyrmions, where defects can have strikingly different consequences, including promoting or suppressing skyrmion formation, stabilizing competing chiral textures, and pinning or scattering them. Predicting how defect type and density affect skyrmion behavior remains an outstanding challenge, particularly given thermal effects.  Thermal energy competes with disorder-induced energy barriers, causing thermally activated motion (creep) below the depinning current density.  Here, we tune the defect density of FeGe films by neon-ion irradiation, extract the depinning current density from the topological Hall resistivity, and perform micromagnetic simulations to determine how defect-induced changes in magnetic interactions control skyrmion dynamics. This current density rises with defect density and decreases with temperature between 120 and \qty{160}{\kelvin}, consistent with creep. Micromagnetic simulations show that defects weakening the exchange or the magnetization pin skyrmions, whereas those weakening the Dzyaloshinskii--Moriya interaction scatter them. Finally, a rigid-skyrmion model incorporating the simulated pinning energies, thermal activation, and collective motion reproduces the measured depinning force within a factor of two. These results shed light on how defects influence skyrmion motion, advancing efforts to engineer skyrmion transport in spintronic devices.
\end{abstract}

\section{Introduction}\label{sec:intro}

Topological spin textures, such as magnetic skyrmions, are nanoscale swirls of magnetic moments that behave as particles\cite{muhlbauer2009skyrmion,yu2010real,nagaosa2013topological}. Their topology makes them stable against continuous deformation, and a spin-polarized current can move them at low current densities\cite{nagaosa2013topological,jonietz2010spin,schulz2012emergent,iwasaki2013universal}. Skyrmions are therefore candidates for information carriers in racetrack memory, logic and neuromorphic computing\cite{fert2013skyrmions,zhang2015magnetic,song2020skyrmion,fert2017magnetic}. These devices place two competing demands on   skyrmions\cite{fert2017magnetic,reichhardt2022statics}. Skyrmions must move at low current, which limits power consumption and Joule heating. They must also stay in place when no current flows, so that thermal fluctuations do not erase stored information. Meeting both demands at once remains a central challenge for skyrmion devices\cite{reichhardt2022statics}.

This challenge is governed by the disorder landscape of the host material\cite{reichhardt2022statics}. Defects can play distinct roles in skyrmion dynamics. They can act as pinning centers that localize skyrmions, or as scattering centers that alter their trajectories without confining them\cite{limafernandes2018universality,toscano2019traps}. Pinning can enhance information retention by stabilizing skyrmions against unwanted motion, but also increases the current required to initiate transport\cite{reichhardt2022statics}. In contrast, weakly interacting defects may mainly scatter skyrmions while preserving their overall mobility. At zero temperature, pinned skyrmions move only when the current density exceeds a threshold, the depinning current density\cite{lin2013particle,reichhardt2022statics}. At finite temperature, disorder also allows thermally activated motion below this threshold, a regime called creep\cite{lin2013particle,luo2020creep}, depicted in \fref[a]{fig:single-defect}. Consequently, disorder influences both the efficiency of skyrmion transport and the long-term stability of stored information.

More broadly, skyrmions belong to a class of emergent objects whose dynamics are governed by disorder, including superconducting vortices, charge-density waves and magnetic domain walls\cite{fisher1998collective,blatter1994vortices,gruner1988dynamics,lemerle1998domain}. Across these systems, disorder controls the transition between pinned and mobile states through depinning and creep\cite{fisher1998collective}. These processes have been studied extensively for superconducting vortices and magnetic domain walls\cite{blatter1994vortices,eley2017universal,lemerle1998domain,jeudy2016universal}. Even so, a predictive relationship between microscopic disorder and macroscopic dynamics remains a central challenge in condensed matter physics\cite{fisher1998collective,eley2017universal}. For skyrmions, creep has been reported in MnSi, Co$_9$Zn$_9$Mn$_2$ and Gd$_2$PdSi$_3$\cite{luo2020creep,littlehales2026emergent,peng2021dynamic,birch2024dynamic}. However, it remains unclear how different defect populations influence the dynamics. In particular, it is unclear whether they mainly pin or scatter skyrmions, and how their type and density affect depinning and creep. Collective depinning is usually simulated with particle models that prescribe the skyrmion--defect interaction directly, as a well of chosen depth and width\cite{reichhardt2015collective}. In these models, the interaction is not linked to how a defect changes the local magnetic parameters, which set its strength and sign\cite{limafernandes2018universality,toscano2019traps}.

Despite its central role, disorder is frequently treated as an uncontrolled material characteristic. It is seldom used as a quantitative design parameter. As a result, comparisons among experiments, materials and theoretical models remain difficult. Predictive frameworks linking defect populations to depinning and creep are still lacking. Such a framework could allow disorder to be engineered in skyrmion devices, to optimize mobility and stability together. It could also help address a challenge shared by other driven systems in disordered media.

Here, we address this challenge for skyrmions by tuning disorder in FeGe films through ion-beam modification\cite{venuti2024inducing,gupta2026disorder}. We quantify its effect on both depinning and thermally activated motion. We detect the onset of skyrmion motion from the current-induced reduction of the topological Hall resistivity\cite{schulz2012emergent}. From this reduction, we extract the depinning current density of films with increasing defect density, over a range of temperatures. To identify which defects pin skyrmions, we model each defect as a local reduction in the magnetic parameters. We calculate the resulting pinning energies with micromagnetic simulations of skyrmions in a three-dimensional disorder landscape. We then use these energies in a rigid-skyrmion model and kinetic Monte Carlo calculations, which add thermal activation and collective motion. This approach allows us to distinguish defects that pin skyrmions from those that scatter them, and to connect defect density to both depinning and creep. Defects that weaken the exchange or the saturation magnetization pin a skyrmion, and defects that weaken the Dzyaloshinskii--Moriya interaction scatter it. Over a wide range of fields, the depinning current density rises with defect density and decreases with increasing temperature, consistent with creep. Without a fitted pinning potential, the model reproduces the measured depinning force within a factor of two. Our results link engineered disorder quantitatively to skyrmion dynamics. They could provide a foundation for understanding intrinsic disorder in skyrmion hosts, and for engineering energy landscapes that control the transport and stability of skyrmions.

\section{Results}\label{sec:results}

\subsection{Engineered disorder landscape in FeGe films}\label{sec:res-samples}

We study \qty{80}{\nano\metre}-thick B20-phase FeGe films grown on Si(111) by molecular beam epitaxy. We chose FeGe because it hosts skyrmions over a wide temperature range, allowing us to study the effects of thermal energy\cite{huang2012extended, gallagher2017robust}, and its epitaxial films show a topological Hall signal up to \qty{275}{\kelvin}\cite{gallagher2017robust}. We provide details on growth and microstructural characterization in the Methods section. To add defects, we irradiated films with \qty{400}{\kilo\electronvolt} Ne$^{++}$ ions: sample S1 at a fluence of $10^{11}$ \unit[per-mode=symbol]{\ions\per\square\centi\metre}, S2 at $10^{12}$ \unit[per-mode=symbol]{\ions\per\square\centi\metre} and S3 at $10^{13}$ \unit[per-mode=symbol]{\ions\per\square\centi\metre}. Sample S0 was not irradiated and serves as a reference. We chose the ion energy and fluences using Stopping and Range of Ions in Matter (SRIM) calculations\cite{ziegler2010srim}, which predict the displacements per atom through the film thickness\cite{gupta2026disorder}.

In earlier work, cross-sectional scanning transmission electron microscopy of irradiated FeGe films showed dispersed defect clusters a few nanometers across, with a higher areal defect density, $n_\mathrm{d}$, at higher fluence\cite{gupta2026disorder}. From these images, we estimate that $n_\mathrm{d}$ increases about sevenfold from S1 to S3. The estimated densities and details of the estimate are provided in the Methods section.

Ion-beam modification also changes the topological Hall signal, which arises from chiral spin textures. In our earlier work, ion irradiation extended this signal from temperatures above about \qty{80}{\kelvin} in the unirradiated film down to \qty{4}{\kelvin} in the more heavily irradiated films\cite{gupta2026disorder}. Skyrmions in FeGe have been imaged extensively in thinned single crystals, nanostripes and epitaxial films, by Lorentz transmission electron microscopy and electron holography\cite{yu2011near,yu2012skyrmion,shibata2013towards,du2015edge,jin2017control,zheng2018experimental,ahmed2018chiral,tang2021magnetic,twitchett2022confinement,zheng2022skyrmion} and by resonant x-ray imaging\cite{birch2020real,littlehales2022enhanced}, at temperatures from about \qty{95}{\kelvin} to near room temperature. Skyrmions also form in structurally disordered FeGe. In polycrystalline B20 FeGe films, skyrmions and helices thread through neighboring grains, and their helicity reverses at boundaries between grains of opposite crystal chirality\cite{nguyen2022disentangling}. Amorphous and nanogranular FeGe films, which lack long-range crystalline order, host isolated skyrmions and disordered skyrmion phases\cite{streubel2021chiral,zielinski2025magnetic}. These observations support the assignment of the topological Hall signal in S0 to skyrmions, and the persistence of skyrmions in disordered FeGe makes them a likely origin of the signal in the irradiated films as well. However, we have not imaged the topological textures in our irradiated films, and transport alone cannot identify them. These may include a disordered skyrmion phase, antiskyrmions\cite{venuti2024inducing} or other chiral textures\cite{gupta2026disorder}. All measurements in this work are between 120 and \qty{160}{\kelvin}, where S0 also shows a topological Hall signal. We therefore describe the textures in all four films as skyrmions.

\subsection{Pinning and deflection of skyrmions by a single defect}\label{sec:res-single-defect}

Skyrmions in FeGe emerge from a competition among four magnetic energy terms. The symmetric exchange, with stiffness $A$, favors parallel spins. The bulk Dzyaloshinskii--Moriya interaction, $D$, favors a rotation between neighboring spins\cite{nagaosa2013topological}. The Zeeman energy, set by the saturation magnetization $\Ms$ and the field $\mathbf{B}$, favors magnetization along $\mathbf{B}$. Finally, long-range magnetostatic interactions contribute to the demagnetization energy $E_\mathrm{d}$:

\begin{equation}
E=\int\Bigl[A(\mathbf{r})\,(\nabla\mathbf{m})^{2}+D(\mathbf{r})\,\mathbf{m}\cdot(\nabla\times\mathbf{m})
-K_\mathrm{u}\,(\mathbf{m}\cdot\hat{\mathbf{z}})^{2}
-\Ms(\mathbf{r})\,\mathbf{B}\cdot\mathbf{m}\Bigr]\,\mathrm{d}V+E_\mathrm{d},
\label{eq:energy}
\end{equation}

\noindent where $\mathbf{m}$ is the unit magnetization at position $\mathbf{r}$, and $K_\mathrm{u}$ is the uniaxial anisotropy along the film normal $\hat{\mathbf{z}}$ reported in FeGe films on Si(111)\cite{huang2012extended,porter2014scattering,ahmed2018chiral,spencer2018helical}. We neglect $K_\mathrm{u}$ because its magnitude in FeGe films, about \qty{14}{\kilo\joule\per\cubic\metre}\cite{porter2014scattering}, is less than 10\% of the Zeeman energy density at the field used in our simulations. We also neglect the cubic magnetocrystalline anisotropy, which is small compared with the exchange energy in FeGe\cite{lundgren1970helical}. A defect that modifies $A$, $D$ or $\Ms$ changes these energies locally, consequently affecting the energy of an overlapping skyrmion\cite{toscano2019traps}.

\begin{figure*}[!htbp]
    \centering
    \captionsetup{justification=raggedright, singlelinecheck=false}

    \begin{subcaptiongroup}
        \phantomcaption\label{fig:single-defect:a}%
        \phantomcaption\label{fig:single-defect:b}%
        \phantomcaption\label{fig:single-defect:c}%
        \phantomcaption\label{fig:single-defect:d}%
        \phantomcaption\label{fig:single-defect:e}%
        \phantomcaption\label{fig:single-defect:f}%
    \end{subcaptiongroup}
    \includegraphics[width=\textwidth]{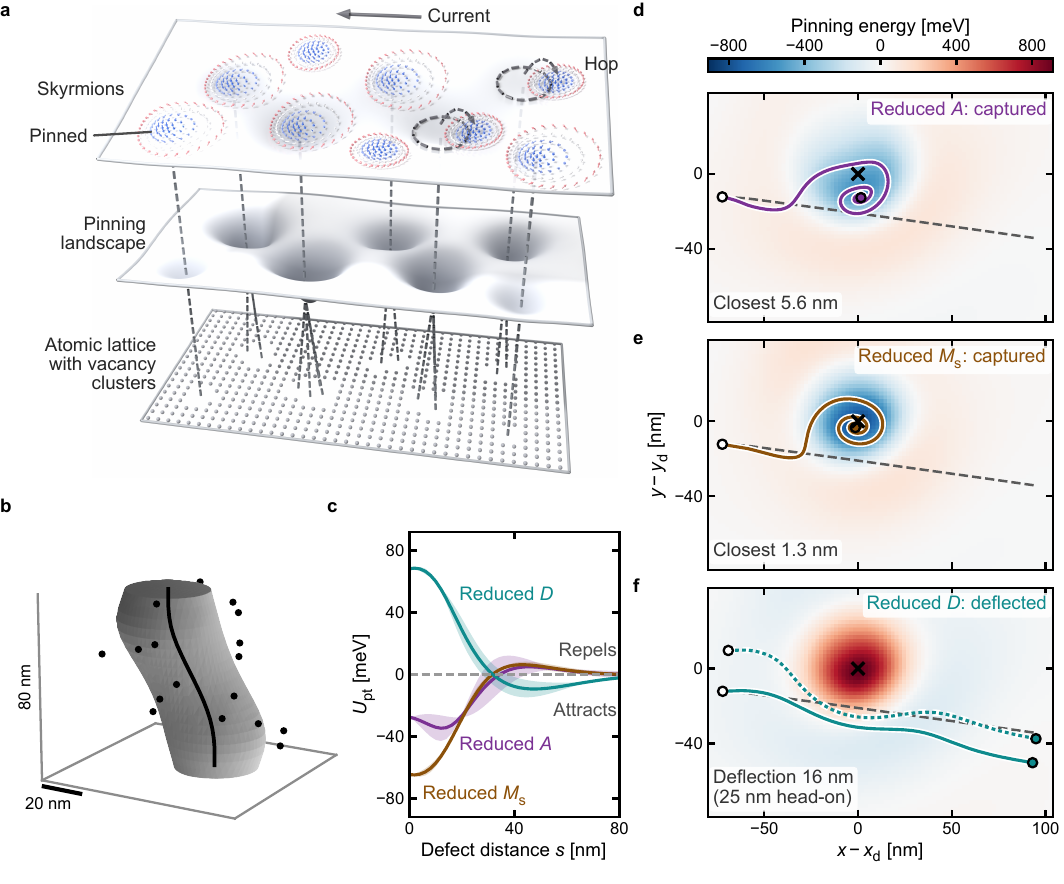}
    \caption{\textbf{Skyrmion pinning and deflection by defects.}
    \textbf{a}~Schematic of thermally activated skyrmion hopping between wells created by vacancy clusters (not to scale). Dashed lines link clusters, wells, and skyrmions; dashed circles mark positions before a hop. Arrow color shows $m_z$ (red, $+1$; blue, $-1$).
    \textbf{b}~Relaxed micromagnetic skyrmion in the 80-nm film at a mean defect spacing of \qty{10}{\nano\metre}. Gray surface, $m_z=0$. Black line, skyrmion axis; black dots, defect centers within \qty{35}{\nano\metre} of the axis. Each defect lowers $A$, $D$ and $\Ms$ by 50, 40 and 30\% at its center.
    \textbf{c}~Interaction energy $U_\mathrm{pt}$ against the distance $s$ between the skyrmion center and one defect at mid-depth that lowers $A$, $D$ or $\Ms$ by 30\%. Lines, mean of the $x$ and $y$ cuts; bands, their spread.
    \textbf{d}--\textbf{f}~Tracks of the mid-depth skyrmion center at a drive force of \qty{2}{\pico\newton}. One defect lowers $A$ (\textbf{d}), $\Ms$ (\textbf{e}) or $D$ (\textbf{f}) by 30\%. Cross, defect center; open and filled circles, start and end of each track; dashed line, defect-free track; dotted line, head-on approach. Background color, pinning energy with the skyrmion center at each position (color bar).}
    \label{fig:single-defect}
\end{figure*}

To determine whether defects introduced by ion-beam modification\cite{gupta2026disorder} pin or scatter skyrmions, we perform micromagnetic simulations using mumax+\cite{moreels2026mumaxplus} of an 80-nm-thick FeGe film at $B=\qty{520}{\milli\tesla}$ and $T=0$. We model the skyrmion as a three-dimensional texture that extends throughout the film thickness, and one defect as a Gaussian of standard deviation $\sigma=\qty{2.5}{\nano\metre}$, about \qty{6}{\nano\metre} wide at half maximum. This length scale is chosen to represent a vacancy cluster, which is substantially larger than a single vacancy or interstitial. A relaxed skyrmion overlaps multiple such defects, as depicted in \fref[b]{fig:single-defect}. Detailed information on simulation parameters and implementation is available in the Methods section. Because the effect of these defects on the magnetic landscape is unknown, we consider three separate cases in which a defect locally reduces either the exchange stiffness ($A$), the Dzyaloshinskii--Moriya interaction constant ($D$), or the saturation magnetization (\Ms). In each case, we assume a 30\% reduction in the corresponding parameter at the defect center.

For each case, we calculate the interaction energy $U_\mathrm{pt}$ as a function of the in-plane distance $s$ between the defect and the skyrmion center, both at mid-depth. Here, $U_\mathrm{pt}$ is the energy change when the defect is added, relative to a defect far from the skyrmion at $s=\qty{126}{\nano\metre}$. To calculate $U_\mathrm{pt}$, we first relax the skyrmion in a defect-free film. We then incorporate the defect without letting the magnetization relax again, so that $U_\mathrm{pt}$ describes the energy landscape seen by an undeformed skyrmion. Because a skyrmion is drawn toward lower energy, a defect with $U_\mathrm{pt}<0$ acts as an energy well that attracts the skyrmion and can pin it. A defect with $U_\mathrm{pt}>0$ instead acts as an energy barrier that repels the skyrmion and deflects it.

Defects that reduce $A$ or $\Ms$ attract the skyrmion, whereas defects that reduce $D$ repel it. This difference appears in \fref[c]{fig:single-defect} as an energy well for reduced $A$ or $\Ms$ and an energy barrier for reduced $D$. A reduced $A$ lowers the exchange-energy cost of the skyrmion, in which the magnetization rotates by \ang{180} from the edge to the core. A reduced $\Ms$ lowers the Zeeman-energy cost of the core, where the magnetization points against the applied field. The demagnetization energy offsets part of this gain, and we provide both contributions in Supplementary Note~1. In contrast, a reduced $D$ weakens the interaction that stabilizes the skyrmion\cite{toscano2019traps}.

To see how a moving skyrmion responds to these wells and barriers, we drive the skyrmion past a defect at a constant force. Defects that reduce $A$ or $\Ms$ capture the skyrmion, and its trajectory in \fref[d, e]{fig:single-defect} spirals toward the defect center. In contrast, the trajectory in \fref[f]{fig:single-defect} passes around a defect that reduces $D$, which deflects the skyrmion without capturing it. In each panel, the dashed line marks the straight trajectory that the skyrmion would follow without a defect. The deflection is larger when the skyrmion is aimed directly toward the defect center. The starting positions and the criteria used to distinguish capture from passage are provided in Supplementary Note~1.

These simulations show that a defect can pin or scatter a skyrmion, depending on which magnetic parameter it reduces. If the defects in our films act mainly as pinning sites, skyrmions should start to move only above a threshold current density, and this threshold should increase with defect density. We test both expectations with transport measurements, first by determining this threshold in the unirradiated film and then by testing how it changes with ion fluence.

\subsection{Skyrmion depinning and creep in unirradiated FeGe films}\label{sec:res-depinning-S0}

In this section, we first determine the current density at which skyrmions begin to move in the unirradiated film S0, which serves as the reference for the irradiated films. Although S0 was not irradiated, it likely contains intrinsic disorder from film growth and ion milling, which can also pin skyrmions.

An electric current moves skyrmions via spin-transfer torque from its spin-polarized conduction electrons\cite{jonietz2010spin,iwasaki2013universal}. Without defects, the skyrmion speed is proportional to the current density\cite{iwasaki2013universal}. When defects pin the skyrmions, motion instead begins at an effective depinning current density that depends on temperature because of creep\cite{luo2020creep}. Conduction electrons that pass through a skyrmion acquire a Berry phase, which deflects them and produces the topological Hall signal\cite{nagaosa2013topological,schulz2012emergent}. When the skyrmions move, they generate an emergent electric field that opposes this deflection, so the topological Hall resistivity $\rhoTHE$ decreases\cite{zang2011dynamics,schulz2012emergent}. If this field alone causes the reduction $\Delta\rhoTHE$ of the topological Hall resistivity at a DC current density $j_\mathrm{DC}$, the skyrmion speed is

\begin{equation}
v_\mathrm{sk}=\frac{j_\mathrm{DC}\,\Delta\rhoTHE}{P\Beff},
\label{eq:vsk}
\end{equation}

where $P$ is the spin polarization of the current and $\Beff=h/(eA_\mathrm{sk})$ is the emergent field of one flux quantum $h/e$ per skyrmion cell of area $A_\mathrm{sk}$\cite{schulz2012emergent}. We refer to $v_\mathrm{sk}$ as the Hall-derived skyrmion speed.

To identify the onset of skyrmion motion in the unirradiated Hall bar, S0, we measure its topological Hall resistivity $\rhoTHE$ under an applied DC current density $j_\mathrm{DC}$. A fixed AC current superimposed on $j_\mathrm{DC}$ gives the differential Hall resistivity $\rhoxy$, the product of the film thickness and $\mathrm{d}V_{xy}/\mathrm{d}I$ at the DC current $I_\mathrm{DC}$. Experimental details about the current source and the lock-in detection techniques are provided in the Methods section. We write $\rhoxy=R_0\muo H+\Rs M+\rhoTHE$, with ordinary and anomalous Hall coefficients $R_0$ and $\Rs$, and magnetization $M$. At high field, the magnetization is nearly uniform, so we assume that the topological Hall contribution vanishes. A linear fit of $\rho_{xy}/\mu_0H$ against $M/\mu_0H$ between 2.5 and 3.0 T then gives $R_0$ from the intercept and $\Rs$ from the slope. We subtract these two contributions at all fields to obtain $\rho_\mathrm{THE}$.

The topological Hall resistivity of S0 decreases with increasing DC current, as illustrated in \fref[a]{fig:depinning-anatomy} at \qty{140}{\kelvin}. At our reference field of \qty{-440}{\milli\tesla}, which we use throughout this work unless stated otherwise, $\rhoTHE$ falls by more than half over the currents shown. We extract the effective depinning current density from the corresponding change $\Delta\rhoTHE$, plotted in \fref[b]{fig:depinning-anatomy}. \Fref[c]{fig:depinning-anatomy} displays the skyrmion speed, calculated from the data in \fref[b]{fig:depinning-anatomy} and equation~\eqref{eq:vsk}.

\begin{figure*}[!htbp]
    \centering
    \captionsetup{justification=raggedright, singlelinecheck=false}

    \begin{subcaptiongroup}
        \phantomcaption\label{fig:depinning-anatomy:a}%
        \phantomcaption\label{fig:depinning-anatomy:b}%
        \phantomcaption\label{fig:depinning-anatomy:c}%
    \end{subcaptiongroup}
    \includegraphics[width=\textwidth]{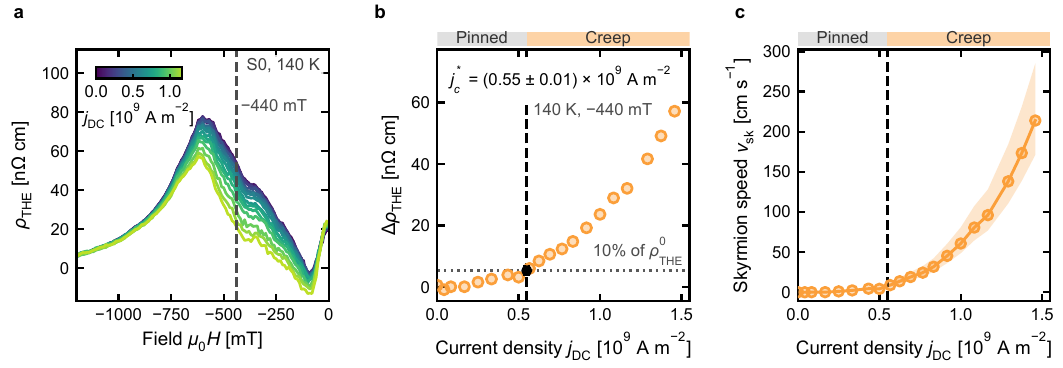}
    \caption{\textbf{Current dependence of the topological Hall resistivity of the unirradiated film S0 at \qty{140}{\kelvin}.}
    \textbf{a}~Topological Hall resistivity $\rhoTHE$ against field on the down-sweep, for DC current densities $j_\mathrm{DC}$ of $(0\text{--}1.17)\times10^{9}$\,\unit{\ampere\per\square\metre} (color bar). The dashed line marks \qty{-440}{\milli\tesla}, the field used in \textbf{b} and \textbf{c}.
    \textbf{b}~$\Delta\rhoTHE$ is the reduction of the topological Hall resistivity against $j_\mathrm{DC}$ (open circles). The dotted line marks 10\% of the zero-current value $\rhoTHE^{0}$. The filled circle and vertical dashed line mark the depinning current density $j_c^*$. Error bar, shift of $j_c^*$ when the threshold moves by the standard deviation of the four lowest-current points. Labeled strips above \textbf{b} and \textbf{c} mark the pinned and creep regimes.
    \textbf{c}~Skyrmion speed $v_\mathrm{sk}$ from equation~\eqref{eq:vsk}. Open circles and line show the results using spin polarization $P=0.4$, while the band shows results for the range $P=0.3$--0.5. The dashed line marks $j_c^*$.}
    \label{fig:depinning-anatomy}
\end{figure*}

At a fixed field, we define the change in topological Hall resistivity as $\Delta\rhoTHE(j_\mathrm{DC})=\rhoTHE^{0}-\rhoTHE(j_\mathrm{DC})$, where $\rho_\mathrm{THE}^0$ is the mean of $\rho_\mathrm{THE}$ measured at the four lowest current densities. Earlier work used the reduction of the topological Hall signal to detect skyrmion motion\cite{schulz2012emergent,liang2015current,littlehales2026emergent}. We define the effective depinning current density $j_c^*$ as the current density at which $\Delta\rhoTHE$ first reaches 10\% of $\rhoTHE^{0}$. At finite temperature, $j_c^*$ marks the current density above which creep becomes measurable, and it is lower than the depinning current density at zero temperature.
 To estimate the error bar on $j_c^*$, we shift the 10\% threshold by the standard deviation of $\Delta\rho_\mathrm{THE}$ at the four lowest current densities. The error bar is the resulting shift of $j_c^*$, and it is smaller than the symbol in \fref[b]{fig:depinning-anatomy}. As a consistency check, we also extract a threshold by fitting $\Delta\rhoTHE(j_\mathrm{DC})$ with error, logistic and Gompertz functions. For each fit, the threshold current density is defined as the intersection of the low-current plateau with the tangent drawn at the point of maximum slope\cite{littlehales2026emergent}. This definition gives a threshold about 1.5 times $j_c^*$ for the data in \fref[b]{fig:depinning-anatomy}. Details of the three-function fits for all four films are provided in Supplementary Note~2.

In \fref[b, c]{fig:depinning-anatomy}, the regions below and above $j_c^*$ are marked as the pinned and creep regimes, respectively. Once the applied current is sufficient to overcome pinning, skyrmions enter the flow regime, where $v_\mathrm{sk}$ is proportional to $j_\mathrm{DC}$\cite{iwasaki2013universal}. Equation~\eqref{eq:vsk} then predicts that $\Delta\rhoTHE$ saturates at a constant value. Although $\Delta\rhoTHE$ does not saturate within our measured current range, its current dependence does provide a clear signature of the pinned and creep regions of the skyrmions.

To estimate how fast the skyrmions move in S0 once they depin, we calculate $v_\mathrm{sk}$ from equation~\eqref{eq:vsk}. In this calculation, we use $P=0.4$, between the values of 0.08 and 0.7 used for FeGe\cite{leroux2018skyrmion,song2024steady}, and $\Beff=\qty{0.975}{\tesla}$ corresponding to a triangular skyrmion lattice whose lattice constant equals the helical period of FeGe, \qty{70}{\nano\metre}\cite{leroux2018skyrmion,gupta2026disorder,gallagher2017robust}. The skyrmion speed in \fref[c]{fig:depinning-anatomy} is small below $j_c^*$ and increases by more than an order of magnitude above it. To compare the skyrmion speed with the speed of the conduction electrons that drive the skyrmions, we calculate the carrier drift velocity $v_e=j_\mathrm{DC}R_0$. In the flow regime, skyrmions driven by spin-transfer torque approach $v_e$\cite{liang2015current,birch2024dynamic,littlehales2026emergent}. We estimate $v_e\approx\qty{10.6}{\metre\per\second}$ at the highest current, and $v_\mathrm{sk}$ of S0 is about a fifth of this value.

To assess whether the reduction in $\rhoTHE$ necessarily reflects skyrmion motion, we examine other current-induced effects that could diminish the topological Hall signal independently of depinning and creep. For example, Joule heating and current-induced unwinding could lower $\rhoTHE$ without skyrmion motion. Joule heating is unlikely to explain the fall of $\rhoTHE$. From $\rhoxx$ thermometry, we estimate a temperature rise of 2--\qty{4}{\kelvin} at the highest current, and our temperature-dependent data show that heating would raise $\rhoTHE$ in this region of the skyrmion phase. Current-induced unwinding of metastable skyrmions can also reduce the topological Hall signal, as observed in  MnSi\cite{kagawa2017current}. However, the Hall response in our films is reversible within experimental resolution, ruling out significant skyrmion unwinding. These observations argue against heating and unwinding as the origin of the reduced Hall signal.

\subsection{Evolution of skyrmion depinning and creep with defect density}\label{sec:res-defect-density}

We now conduct these measurements on the irradiated films to determine how added defects change the depinning current density. Ion irradiation changes the topological Hall signal even without a DC current. With increasing ion fluence, the $\rhoTHE$ peak in \fref[a]{fig:defect-density} grows and shifts to weaker fields. Throughout the measurement temperature range, S3 consistently exhibits the highest $j_c^*$ and S0 the lowest, as plotted in \fref[b]{fig:defect-density}. Because disorder modifies the shape and the field range of the topological Hall signal, the relative ordering of $j_c^*$ among the films depends on the applied field. We describe the field dependence of $j_c^*$ in Supplementary Note~2.

\begin{figure*}[!htbp]
    \centering
    \captionsetup{justification=raggedright, singlelinecheck=false}

    \begin{subcaptiongroup}
        \phantomcaption\label{fig:defect-density:a}%
        \phantomcaption\label{fig:defect-density:b}%
        \phantomcaption\label{fig:defect-density:c}%
        \phantomcaption\label{fig:defect-density:d}%
    \end{subcaptiongroup}
    \includegraphics[width=\textwidth]{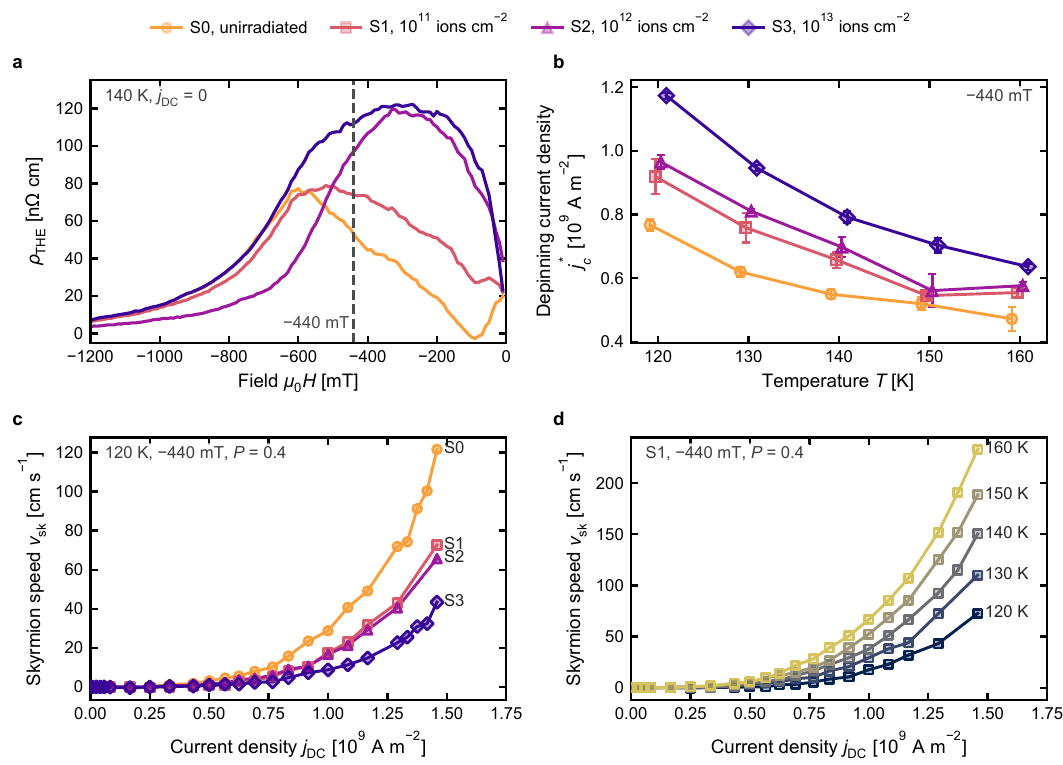}
    \caption{\textbf{Depinning current density and skyrmion speed of films S0, S1, S2 and S3.}
    Ion fluence increases from S0 (unirradiated) to S3, as listed in the legend in units of \unit[per-mode=symbol]{\ions\per\square\centi\metre}. Colors and marker shapes follow the legend in \textbf{a}--\textbf{c}.
    \textbf{a}~$\rhoTHE$ against field $\muo H$ at \qty{140}{\kelvin} and $j_\mathrm{DC}=0$. The dashed line marks \qty{-440}{\milli\tesla}, the field used in \textbf{b}--\textbf{d}.
    \textbf{b}~Depinning current density $j_c^*$ against temperature $T$, defined as in \fref[b]{fig:depinning-anatomy}, with error bars as there. Points are offset by up to \qty{0.9}{\kelvin} for clarity.
    \textbf{c}~Skyrmion speed $v_\mathrm{sk}$ against DC current density $j_\mathrm{DC}$ at \qty{120}{\kelvin}.
    \textbf{d}~$v_\mathrm{sk}$ against $j_\mathrm{DC}$ for S1 at 120--\qty{160}{\kelvin}.
    }
    \label{fig:defect-density}
\end{figure*}

In all four films, the depinning current density in \fref[b]{fig:defect-density} decreases with increasing temperature. Over our temperature range, $j_c^*$ falls by about 30\%. This decrease is consistent with creep, in which thermal energy helps skyrmions cross pinning barriers that the drive lowers\cite{lin2013particle,reichhardt2022statics}, as in the Anderson--Kim model of flux creep\cite{anderson1964hard,blatter1994vortices}. It is not specific to our reference field: linear fits to $j_c^*$ at all five temperatures have a negative slope in every film over a wide range of fields, as detailed in Supplementary Note~2. At weak fields, the trend is less regular in S0, because these fields lie near the edge of its topological Hall phase, where $\rhoTHE$ and its change with current are small.

The skyrmion speeds in \fref[c]{fig:defect-density} decrease as the defect density increases. For example, at the highest current, skyrmions in S3 are almost three times slower than in S0, consistent with the higher $j_c^*$ of S3. For each film, we calculate $v_\mathrm{sk}$ with the skyrmion lattice constant estimated from its topological Hall signal.

Skyrmions also move faster at higher temperatures in every film, which suggests creep\cite{lin2013particle,reichhardt2022statics,luo2020creep}. \Fref[d]{fig:defect-density} illustrates this trend for S1, where $v_\mathrm{sk}$ at the highest current increases by approximately a factor of three across the measurement temperature range. This enhancement is even more pronounced in S3 than in S0. However, temperature-dependent changes in both $P$ and the skyrmion lattice constant may also contribute to the observed increase in $v_\mathrm{sk}$ through their role in equation~\eqref{eq:vsk}.

To determine why skyrmions move more slowly in the irradiated films, we estimate the effective pinning barrier $U$ that they must overcome at the applied drive. In the creep regime, $v_\mathrm{sk}\propto\exp[-U/(k_\mathrm{B}T)]$, where $k_\mathrm{B}$ is the Boltzmann constant\cite{blatter1994vortices,lin2013particle}. We obtain $U$ from linear fits of $\ln v_\mathrm{sk}$ at the highest current density against $1/T$ at all five temperatures. The barrier increases from about \qty{40}{\milli\electronvolt} in S0 to \qty{56}{\milli\electronvolt} in S3, with similar intermediate values in S1 and S2. If only the barrier differed between the films, this increase would make skyrmions in S3 three to four times slower than in S0, comparable to the measured factor of two to three. Superconducting vortices in the Anderson--Kim regime behave similarly: their creep rate, which scales as $k_\mathrm{B}T/U$, decreases as $U$ increases\cite{blatter1994vortices,eley2017universal}. The barriers of all films at five fields are provided in Supplementary Note~3. These measurements indicate that added defects increase the depinning current density, while thermal energy reduces it. To find how much each contributes, we next turn to simulations.

\subsection{Simulated depinning force with defects, temperature and collective motion}\label{sec:res-creep-force}

In our films, a skyrmion interacts with many defects simultaneously, rather than with a single defect cluster. To determine how defects, thermal energy and collective motion each affect the force needed to depin a skyrmion, we extend the single-defect simulations to many defects and then add thermal activation and collective motion one at a time. To compare the simulations with the measured $j_c^*$, we express the current as a drive force per skyrmion, $F=\kappa Pj_\mathrm{DC}$, with $\kappa=|Q|(h/e)t$ for film thickness $t$ and skyrmion number $|Q|=1$\cite{everschor2011rotational,iwasaki2013universal}. The measured depinning force per skyrmion is $F^*=\kappa Pj_c^*$, which is at most about \qty{0.1}{\pico\newton} at \qty{160}{\kelvin}. This conversion assumes that the textures in the irradiated films are skyrmions, as do our simulations and the skyrmion speeds in \fref[c, d]{fig:defect-density}, whereas $j_c^*$ does not depend on this assumption.

First, we calculate the force needed to depin one skyrmion from a barrier created by many defects at $T=0$, where thermal activation is absent. We place defects at random positions in a simulated region that spans the film thickness and is periodic in the film plane. We assume that each defect lowers $A$, $D$ and $\Ms$ together, and we vary the defect density around a reference value $n_\mathrm{d}^{0}=(\qty{10}{\nano\metre})^{-2}$, which lies between the estimated densities of S1 and S2. At $T=0$, the skyrmion is then held by the strongest wells along its path. We raise the drive in small steps and define the depinning force $F_c$ as the drive force at which the skyrmion travels twice the width of the simulated region without being pinned again. In the example of \fref[a]{fig:creep-force-scale}, the skyrmion leaves its first well, hops into a deeper well and depins at a larger force. At $n_\mathrm{d}^{0}$, the median $F_c$ is 50--100 times the measured $F^*$. Considering defects alone, without thermal activation, therefore overestimates the depinning force, which suggests that thermal activation assists skyrmion motion in our films, consistent with creep.

\begin{figure*}[!htbp]
    \centering
    \captionsetup{justification=raggedright, singlelinecheck=false}

    \begin{subcaptiongroup}
        \phantomcaption\label{fig:creep-force-scale:a}%
        \phantomcaption\label{fig:creep-force-scale:b}%
        \phantomcaption\label{fig:creep-force-scale:c}%
    \end{subcaptiongroup}
    \includegraphics[width=\textwidth]{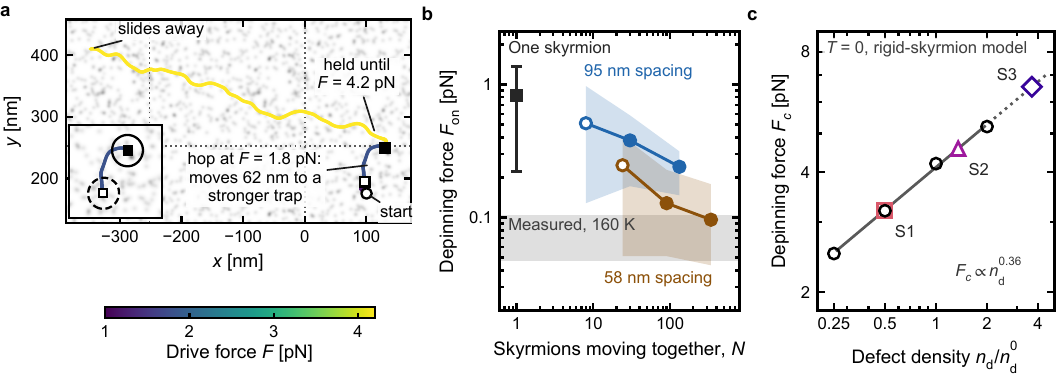}
    \caption{\textbf{Simulated skyrmion depinning in a random defect landscape.}
    \textbf{a}~Micromagnetic track of the mid-depth skyrmion center, colored by drive force $F$ as marked in the color bar. Open circle shows the start; open and filled squares show the rest positions before and after the hop, respectively. Inset, skyrmion edge before (dashed) and after (solid) the hop. Gray regions in the background represent the defects, and dotted lines mark the edges of the periodic simulated region.
    \textbf{b}~Depinning force per skyrmion $F_\mathrm{on}$ at \qty{160}{\kelvin} and $n_\mathrm{d}^{0}$ against the number $N$ of skyrmions in a skyrmion lattice, from kinetic Monte Carlo. Curves are labeled by lattice spacing. Lines show the median results, while the bands show the 10--90\% range of $40$ runs per $N$. Open circles show where lattices distorted to fit the simulated region; filled circles are simulations where distortion $\leq10\%$. Filled square with bar is the median depinning force from one skyrmion simulation with the range showing the 10--90\% range. Gray band shows the measured depinning force from transport experiments; $F^*$ of S0--S3 at \qty{160}{\kelvin} and \qty{-440}{\milli\tesla}.
    \textbf{c}~Depinning force $F_c$ against $n_\mathrm{d}/n_\mathrm{d}^{0}$, from the rigid-skyrmion model. Open circles are the median of $80$ runs per defect density, and the solid line shows the power-law fit, while the dotted line shows extrapolated values. Open square, triangle and diamond mark $F_c$ from the fit at the estimated defect densities of S1, S2 and S3.}
    \label{fig:creep-force-scale}
\end{figure*}

Because micromagnetic simulations with many defects are computationally demanding, we use a rigid-skyrmion model to obtain the defect-density dependence. Like particle-based approaches\cite{reichhardt2015collective}, this model treats skyrmions as rigid objects. However, whereas particle-based models typically assume a pinning potential consisting of two-dimensional wells with prescribed depths and widths, we calculate the pinning landscape directly from the film's three-dimensional defect landscape using micromagnetics. 

For each skyrmion position, the pinning energy is obtained by summing the contributions of all cells in the micromagnetic grid. Each cell contributes according to its local, fractional reduction in $A$, $D$ and $\Ms$ weighted by the energy change of the relaxed skyrmion per unit reduction in that cell, as given by equation~\eqref{eq:rigid-energy}.  Defects throughout the film depth therefore contribute to the pinning landscape based on the local  skyrmion structure. The skyrmion dynamics are then obtained from the Thiele equation, which balances the gyrotropic, dissipative, driving and pinning forces\cite{thiele1973steady}. At $n_\mathrm{d}^{0}$, the model gives a median $F_c$ of \qty{4.2}{\pico\newton}, within 15\% of the \qty{4.9}{\pico\newton} calculated from micromagnetic simulations. It also correctly reproduces whether the skyrmion is pinned or scattered in the four trajectories past one defect, shown in \fref[d--f]{fig:single-defect}, and we compare their closest approaches and deflections in Supplementary Note~1.

The simulated depinning force increases with defect density, in agreement with the measured increase of $j_c^*$ with ion fluence. The fit in \fref[c]{fig:creep-force-scale} gives $F_c\propto n_\mathrm{d}^{0.36}$, so the median $F_c$ scales sublinearly with the defect density, and increasing the number of defects yields diminishing returns in the pinning strength.  Even this trend overestimates the experimental dependence: from S1 to S3, the fit predicts that the force doubles, whereas $j_c^*$ increases by less than 30\%. Sample S0 is excluded from this comparison, because its intrinsic defect density is unknown.

Next, we incorporate thermal activation to determine how much it reduces the depinning force. At \qty{160}{\kelvin}, the force needed to depin a skyrmion is reduced to about one-fifth of its zero-temperature value, as indicated by the filled square in \fref[b]{fig:creep-force-scale}. This strong reduction occurs because most pinning wells are too shallow to retain the skyrmion. A well can trap a skyrmion for a time $\tau$ only if its barrier exceeds $k_\mathrm{B}T\ln(\nu_0\tau)\approx\qty{300}{\milli\electronvolt}$, where $\nu_0$ is the attempt frequency. More than 90\% of the simulated wells lie below this threshold depth, so only the deepest wells are effective pinning sites. The simulated depinning force also decreases steadily with increasing temperature and falls by about 40\% over the measurement temperature range, comparable to the reduction in the measured $j_c^*$. 
Nevertheless, even after accounting for thermal activation, the force needed to depin an isolated skyrmion remains approximately an order of magnitude larger than the measured $F^*$. Details of the hopping rates and drift velocities are provided in the Methods section, and the simulated depinning force at each temperature is reported in Supplementary Note~4.

Finally, we consider collective motion, as the skyrmions may form a lattice. We therefore simulate $N$ skyrmions moving together as a rigid lattice with fixed relative positions. Because the skyrmions occupy different locations within the random defect landscape, each experiences a different pinning force. The total pinning force on the lattice is the sum of these individual forces, whose fluctuations partially cancel when averaged over many skyrmions. As a result, the depinning force per skyrmion decreases with increasing $N$, as evident in \fref[b]{fig:creep-force-scale}. For the lattice spacing estimated from the topological Hall signal, the force of the largest simulated lattice lies within the measured range of $F^*$. In contrast, for the larger spacing that minimizes the simulated interaction energy of two skyrmions, the depinning force remains about twice the upper end of this range.  A rigid skyrmion lattice provides a lower bound on the force needed to depin a skyrmion ensemble, because allowing the lattice to deform enables individual skyrmions to settle into favorable pinning sites and thereby increases the effectiveness of pinning\cite{reichhardt2022statics}.

\tref{tab:force-steps} summarizes the cumulative impact of random defects, thermal activation and collective motion. With all three effects included, the simulated depinning force per skyrmion comes within a factor of about two of the measured $F^*$.  The remaining discrepancy is not unexpected given that the simulations employ a somewhat stronger magnetic field than the experiments and neglect the temperature dependence of $A$, $D$ and $\Ms$ by using their zero-temperature values.

\begin{table}[!htbp]
\caption{\textbf{Simulated and measured depinning force per skyrmion.} Simulated values are medians at
$n_\mathrm{d}^{0}$: $F_c$ at $T=0$ and $F_\mathrm{on}$ at \qty{160}{\kelvin}. The
ratio is to the measured $F^*$ of S0, S1, S2 and S3 at \qty{160}{\kelvin} and \qty{-440}{\milli\tesla}
($P=0.3$--0.5).}
\label{tab:force-steps}
\begin{tabular*}{\textwidth}{@{\extracolsep{\fill}}lcc@{}}
\toprule
Simulation & Force per skyrmion (pN) & Ratio to $F^*$\\
\midrule
Random defects, $T=0$, micromagnetic & 4.9 & 47--104\\
Random defects, $T=0$, rigid skyrmion & 4.2 & 40--90\\
+ temperature (\qty{160}{\kelvin}), one skyrmion & 0.82 & 8--17\\
+ collective motion of a lattice ($N=340$, \qty{58}{\nano\metre}) & 0.096 & 0.9--2.0\\
\midrule
Measured, S0--S3 & 0.047--0.105 & --\\
\bottomrule
\end{tabular*}
\end{table}

\section{Discussion}\label{sec12}

\begin{figure*}[!htbp]
    \centering
    \captionsetup{justification=raggedright, singlelinecheck=false}
    \includegraphics[width=\textwidth]{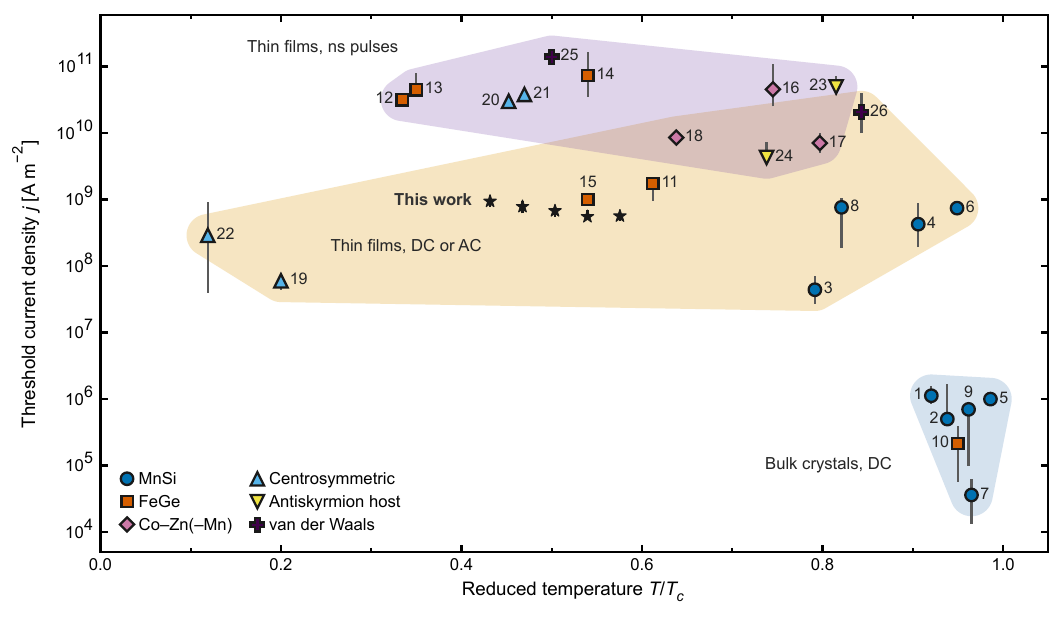}
    \caption{\textbf{Threshold current densities for current-driven skyrmion dynamics.} Threshold current density $j$ against
    reduced temperature $T/T_c$ from the literature\cite{jonietz2010spin,schulz2012emergent,liang2015current,yokouchi2018current,okuyama2019deformation,sato2019slow,luo2020creep,littlehales2026emergent,rucker2026shaking,yu2012skyrmion,yu2020motion,tang2021magnetic,song2024steady,wu2025skyrmion,yu2026current,peng2021dynamic,wang2022electrical,yasin2022real,yu2014biskyrmion,hou2020current,hou2023current,birch2024dynamic,guang2024confined,he2024experimental,park2021neel,zhang2022room}.
    Each marker is the median of the values one source reports, and its vertical line spans the lowest to highest value.
    Marker shape and color give the material class, and numbers identify the sources as numbered in Supplementary Table~2, which lists the reference and the reported values for each. Overlapping markers are shifted by
    up to 0.013 in $T/T_c$. Shaded regions group the sources by sample geometry and current drive. The DC and nanosecond-pulse regions overlap near $10^{10}$\,\unit{\ampere\per\square\metre}. DC includes pulses of
    \qty{0.1}{\milli\second} or longer; nanosecond pulses last \qty{2}{\nano\second} to \qty{1}{\micro\second}. The FeGe
    square in the bulk region is a thin plate under DC current. The stars mark films S0--S3 of this work, and their vertical lines span the values of the four films.}
    \label{fig:landscape}
\end{figure*}

\Fref{fig:landscape} compares the measured $j_c^*$ of our films with threshold current densities reported for other skyrmion hosts. The thresholds vary by several orders of magnitude and depend strongly on the sample geometry and current drive. For example, under DC or low-frequency AC excitations, the median threshold of thin films is about three orders of magnitude higher than that of bulk crystals. Thin films driven by nanosecond current pulses exhibit even higher thresholds, potentially because shorter pulses leave less time for thermally activated hops, thereby suppressing creep. Our $j_c^*$ values lie near the DC thin-film median and are comparable to the current densities that create and move skyrmions in thin FeGe samples studied by Lorentz transmission electron microscopy at similar reduced temperature $T/T_c$, where $T_c$ is the magnetic ordering temperature\cite{yu2020motion,yu2026current}. The data in \fref{fig:landscape} are provided in Supplementary Note~5.

Our simulations suggest a simple rule for which defects pin a skyrmion. A defect attracts a skyrmion when it weakens an energy term that raises the skyrmion energy, and repels it when it weakens a term that lowers this energy. This rule is consistent with the results of Lima Fernandes \etal, who found that the sign of the interaction depends on the defect species\cite{limafernandes2018universality}. Our rigid-skyrmion model is suited to defects much smaller than the skyrmion, as in our films, whereas Gruber \etal\ found that rigid models miss the pinning at the boundary of large skyrmions in thin films\cite{gruber2022skyrmion}.

In conclusion, we have shown how defect type, defect density, and temperature jointly govern skyrmion depinning in FeGe films. By varying the defect density through ion-beam modification, we found that the depinning current density increases with defect density and decreases with increasing temperature, consistent with creep. Simulations that combine micromagnetic pinning energies with thermal activation and collective skyrmion motion reproduce the measured depinning force within a factor of about two. These results have two broad implications. First, the current required to move skyrmions cannot be predicted from the strength of individual pinning sites alone; it must also account for thermal activation and collective effects. Second, the defect type may offer more control over skyrmion motion than the defect density, because it determines whether a defect pins or deflects a skyrmion. This distinction opens opportunities to engineer disorder landscapes that either immobilize skyrmions or guide their trajectories\cite{juge2021helium}. More broadly, our approach could be extended to other topological spin textures whose motion is controlled by disorder, such as antiskyrmions\cite{venuti2024inducing}.

\section{Methods}\label{sec11}

\subsection{Sample growth and microstructural characterization}\label{sec:methods-samples}

B20-type FeGe was grown epitaxially on Si(111) by molecular beam epitaxy at the Platform for Accelerated Realization, Analysis, and Discovery of Interface Materials (PARADIM) at Cornell University. The films were deposited to a nominal thickness of \qty{300}{\nano\metre}, then thinned by ion milling to $t=\qty{80}{\nano\metre}$ at the Center for Integrated Nanotechnologies (CINT) at Sandia National Laboratories, with the final thickness confirmed by atomic force microscopy. The films were diced into $\qtyproduct{6 x 6}{\milli\metre}$ chips for electrical transport measurements and $\qtyproduct{4 x 4}{\milli\metre}$ pieces for magnetometry. Six-terminal Hall bars of width $w=\qty{150}{\micro\metre}$ were patterned by photolithography at the Washington Nanofabrication Facility and broad-beam Ar$^{+}$ ion milling at CINT.

Ion-beam modification of the samples was performed at normal incidence in a \qty{3}{\mega\volt} tandem accelerator at the Ion Beam Materials Laboratory, Los Alamos National Laboratory, which is also part of CINT. The beam current was about \qty{18}{\nano\ampere}, and the base pressure of the chamber was below \qty{2e-6}{\torr}. Further details of film growth, device fabrication and ion irradiation, including SRIM damage profiles, are provided in ref.~\citenum{gupta2026disorder}. Cross-sectional lamellae of films irradiated to $5\times10^{11}$ and $10^{14}$\,\unit[per-mode=symbol]{\ions\per\square\centi\metre} were prepared by focused-ion-beam lift-out in a Thermo Fisher Helios G4 dual-beam instrument, with a final Ga-ion milling step at \qty{5}{\kilo\volt}. They were imaged by medium-angle annular dark-field scanning transmission electron microscopy in an aberration-corrected Thermo Fisher Spectra 300 at \qty{300}{\kilo\volt}\cite{gupta2026disorder}. From these images, we estimated areal defect densities $n_\mathrm{d}$ of about $10^{4}$ and $10^{5}$\,\unit{\per\square\micro\metre} at the lower and higher fluence, respectively. To estimate the defect densities of S1, S2 and S3, we assumed a power law in fluence $\Phi$ through these two values, $n_\mathrm{d}\propto\Phi^{0.43}$. The fluence and estimated defect density of each film are listed in \tref{tab:samples}.

\begin{table}[!htbp]
\caption{\textbf{Sample labels}. S1, S2 and S3 were irradiated with \qty{400}{\kilo\electronvolt} Ne$^{++}$ ions, and S0 was not irradiated.}
\label{tab:samples}
\begin{tabular*}{\textwidth}{@{\extracolsep{\fill}}lcc@{}}
\toprule
Film & Fluence (\unit[per-mode=symbol]{\ions\per\square\centi\metre}) & Estimated defect density (\unit{\per\square\micro\metre})\\
\midrule
S0 & 0 & not known\\
S1 & $10^{11}$ & $5.0\times10^{3}$\\
S2 & $10^{12}$ & $1.35\times10^{4}$\\
S3 & $10^{13}$ & $3.7\times10^{4}$\\
\bottomrule
\end{tabular*}
\end{table}

\subsection{Magneto-transport measurements}\label{sec:methods-transport}

Transport measurements were performed in a Quantum Design DynaCool Physical Property Measurement System (PPMS) with the magnetic field applied along the film normal. A Stanford Research Systems CS580 current source supplied an AC current $I_\mathrm{AC}$ of \qty{1}{\milli\ampere} (r.m.s.) at \qty{17.777}{\hertz} or \qty{13.333}{\hertz}. Its internal DC offset added a DC current $I_\mathrm{DC}$ of 0--\qty{17.5}{\milli\ampere}. The maximum DC current density, $j_\mathrm{DC}=I_\mathrm{DC}/(wt)$, was \qty{1.46e9}{\ampere\per\square\metre}. The transverse Hall voltage $V_{xy}$ passed through an SR560 preamplifier with gain 100, and the longitudinal voltage through one with gain 1. Both preamplifiers were AC-coupled with a 1--\qty{100}{\hertz} band-pass and fed SR830 lock-in amplifiers. We computed $\rhoxy=tV_{xy}/I_\mathrm{AC}$ from the in-phase $V_{xy}$. All films were measured at temperatures ranging from 120 to \qty{160}{\kelvin}, in steps of \qty{10}{\kelvin}. At each temperature and DC current, the current was switched on at zero magnetic field. The field was then swept at \qty{10}{\milli\tesla\per\second} from 0 to \qty{3}{\tesla}, to \qty{-3}{\tesla} and back to \qty{3}{\tesla}. The temperature of the sample stage remained within \qty{0.01}{\kelvin} of the set point. We antisymmetrized the data as $\rhoxy(H)=[\rho_{xy}^{\downarrow}(H)-\rho_{xy}^{\uparrow}(-H)]/2$, where $\downarrow$ and $\uparrow$ denote the down- and up-sweeps. To separate the ordinary and anomalous Hall contributions from $\rhoxy$, we measured the magnetization $M(H,T)$ of each film in a Quantum Design SQUID magnetometer (MPMS3)\cite{gupta2026disorder}. We obtained $R_0$ and $\Rs$ from linear fits of $\rhoxy/\muo H$ against $M/\muo H$ in two high-field windows, 2.5--3.0\,T for each field polarity, and averaged the two fits.

\subsection{Simulations}\label{sec:methods-simulations}

We computed relaxed and current-driven magnetization states using mumax+ version~1.2.1\cite{moreels2026mumaxplus} and the film energy functional in equation~\eqref{eq:energy}. Details of the simulation set-up are provided in Supplementary Note~6. The uniaxial and cubic magnetocrystalline anisotropies were neglected. Away from defects, $A_0=\qty{8.78}{\pico\joule\per\metre}$, $D_0=\qty{1.58}{\milli\joule\per\square\metre}$ and $M_{\mathrm{s}0}=\qty{384}{\kilo\ampere\per\metre}$\cite{beg2015ground}. Simulations were performed over a $\qtyproduct{252 x 252 x 80}{\nano\metre}$ region discretized into  $\qtyproduct{2 x 2 x 4}{\nano\metre}$ cells, with periodic boundary conditions in the film plane and open boundaries along the film normal $z$. An applied field of $B=\qty{520}{\milli\tesla}$ was directed along the $+z$ axis. The reference state consisted of one skyrmion in a defect-free film, relaxed by damped Landau--Lifshitz--Gilbert dynamics at Gilbert damping $\alpha=1$.

Each defect $i$ lowers a material parameter $X\in\{A,D,\Ms\}$ according to 
\begin{equation}
X(\mathbf{r})=X_0\prod_i\bigl[1-d_X\,g_i(\mathbf{r})\bigr],
\label{eq:defects}
\end{equation}
where $g_i(\mathbf{r})=\exp[-|\mathbf{r}-\mathbf{r}_i|^{2}/(2\sigma^{2})]$ is a Gaussian centered at $\mathbf{r}_i$ with $\sigma=\qty{2.5}{\nano\metre}$. The reduction amplitudes are $d_A=0.5$, $d_D=0.4$ and $d_{\Ms}=0.3$. 

Defect centers are distributed uniformly over the simulated volume. For single-defect calculations, a single defect, modeled as a Gaussian, is placed at the film mid-plane, and $U_\mathrm{pt}$ is computed as the change in energy of the fixed reference state upon introducing the defect\cite{toscano2019traps}. Additional details about the defect configurations are provided in Supplementary Note~6.

\textbf{Depinning at $T=0$.} Current-induced motion was modeled considering the Zhang--Li spin-transfer torque\cite{zhang2004roles} with non-adiabatic parameter $\xi=0$. The driving force per skyrmion is $F=\kappa Pj_\mathrm{DC}=G|\mathbf{u}|$ with $\kappa=\qty{3.31e-22}{\newton\square\metre\per\ampere}$, where $\mathbf{u}$ is the spin drift velocity and $G=4\pi|Q|\muo M_{\mathrm{s}0}t/\gamma_0=\qty{2.194}{\pico\newton\nano\second\per\nano\metre}$ is the gyrotropic constant for $|Q|=1$.  Here, $\gamma_0=\qty{2.211e5}{\metre\per\ampere\per\second}$ is the gyromagnetic ratio. Current-driven simulations use $\alpha=0.1$. To determine the depinning force, we increase $F$ in steps of \qty{0.2}{\pico\newton} whenever the skyrmion becomes stationary. The depinning force $F_c$ is the force when the skyrmion has traveled \qty{504}{\nano\metre} from its last pinned position, corresponding to two widths of the simulated region. The full drive protocol is provided in Supplementary Note~6.

\textbf{Rigid-skyrmion model.} We approximate the skyrmion as a rigid object by translating the reference state by $\mathbf{R}$ without deformation and computing its pinning energy to first order in the fractional reductions $\delta_X(\mathbf{r})=1-X(\mathbf{r})/X_0$,
\begin{equation}
U(\mathbf{R})=\sum_{X}\sum_{\mathbf{r}}\delta_X(\mathbf{r})\,W_X(\mathbf{r}-\mathbf{R}),
\label{eq:rigid-energy}
\end{equation}
where $W_X(\mathbf{r})$ is the energy change of the reference state per unit fractional reduction of $X$ in cell $\mathbf{r}$. The skyrmion dynamics are then described by the Thiele equation\cite{thiele1973steady,everschor2011rotational,iwasaki2013universal}
\begin{equation}
\mathbf{G}\times(\mathbf{v}-\mathbf{u})-\mathcal{D}\,(\alpha\mathbf{v}-\xi\mathbf{u})-\nabla U(\mathbf{R})=0,
\label{eq:thiele}
\end{equation}
with velocity $\mathbf{v}=\dot{\mathbf{R}}$, gyrotropic vector $\mathbf{G}=\pm G\hat{\mathbf{z}}$, and dissipation constant $\mathcal{D}$. We test the first-order energy and compare the model with micromagnetic simulations in Supplementary Note~1.

\textbf{Thermal activation and collective motion.} We treat thermal activation as hops of the rigid skyrmion between the wells of the tilted energy $U(\mathbf{R})-\mathbf{F}\cdot\mathbf{R}$, neglecting the gyrotropic force. The hopping rate from well $a$ to a neighboring well $b$ is
\begin{equation}
k_{ab}=\nu_0\exp\!\left(-\frac{\tilde{E}^{\ddagger}_{ab}-\tilde{E}_a}{k_\mathrm{B}T}\right),
\label{eq:kmc-rate}
\end{equation}
where $\tilde{E}_a$ is the tilted minimum of $a$, $\tilde{E}^{\ddagger}_{ab}$ the lowest tilted saddle between $a$ and $b$, and $\nu_0$ the attempt frequency\cite{voter2007kmc}, which we assume to be \qty{1}{\giga\hertz}. From the steady-state occupations of the wells\cite{vankampen2007stochastic}, we obtain the drift velocity $v_\mathrm{d}$, and $F_\mathrm{on}$ is the drive at which $v_\mathrm{d}\tau=\qty{50}{\nano\metre}$, with $\tau\approx\qty{2}{\second}$. For a rigid lattice of $N$ skyrmions, the energy is the sum of $U$ at the lattice sites, and we use the same rates. The steady-state calculation is described in Supplementary Note~4.

\bibliographystyle{sn-nature}
\bibliography{references}%

\section*{Funding}

This work was primarily supported by the U.S. Department of Energy (DOE), Office of Science, Basic Energy Sciences under Award \#DE-SC0026213. Electrical transport studies were carried out in multiple laboratories, including the Washington Clean Energy Testbeds, a facility operated by the University of Washington Clean Energy Institute. FeGe film growth was performed using synthesis facilities at the Platform for the Accelerated Realization, Analysis, and Discovery of Interface Materials (PARADIM), supported by NSF under Cooperative Agreement No.\ DMR-2039380. Part of this work was carried out at the Center for Integrated Nanotechnologies, a DOE Office of Science User Facility, including ion milling for Hall bar preparation (at Sandia National Laboratories) and ion-beam modification of the samples (at Los Alamos National Laboratory). Sandia National Laboratories is managed and operated by NTESS, LLC, a wholly owned subsidiary of Honeywell International, Inc., for the U.S. DOE's National Nuclear Security Administration. Los Alamos National Laboratory is managed by Triad National Security, LLC for the U.S. DOE's NNSA under contract 89233218CNA000001.

\section*{Author contributions}

S.E. conceived and designed the experiment. H.P. grew the FeGe films. Y.W. performed the ion-beam modification. R.M.G. and T.-M.L.
assisted with Hall bar fabrication. C.G. performed the transport measurements, analyzed the data, as well as designed and ran all simulations. J.A.-S. assisted with preliminary electrical transport measurements. C.G. and S.E. wrote the manuscript. All authors commented on the manuscript.

\section*{Competing interests}

The authors declare no competing interests.

\clearpage


\section*{Supplementary material}

# Supplementary Information for: Dynamics of topological spin textures in disordered FeGe thin films


Chaman Gupta[1], Joss Ayres-Sims[2], Rebeca M. Gurrola[3], Hanjong Paik[4], Yongqiang Wang[5], Tzu-Ming Lu[3], and Serena Eley[6,*]

[1]Department of Materials Science and Engineering, University of Washington, Seattle, WA 98195, USA
[2]Department of Physics, University of Washington, Seattle, WA 98195, USA
[3]Center for Integrated Nanotechnologies, Sandia National Laboratories, Albuquerque, NM 87123, USA
[4]School of Electrical and Computer Engineering, University of Oklahoma, Norman, OK 73019, USA
[5]Center for Integrated Nanotechnologies, Los Alamos National Laboratory, Los Alamos, NM 87545, USA
[6]Department of Electrical and Computer Engineering, University of Washington, Seattle, WA 98195, USA
[*]Corresponding author: serename@uw.edu




## Supplementary Note 1: Rigid-skyrmion model and its test against micromagnetics

To test whether the rigid-skyrmion model can replace micromagnetic simulations of a skyrmion in a disordered film, we compare its first-order energy with the full micromagnetic energy of the same fixed texture, and its trajectories past one defect with micromagnetic trajectories. For single defects at 520 mT, the two energies agree within 2%. The model also reproduces whether the skyrmion is captured or passes the defect in each of the four micromagnetic runs of Fig. 1d–f of the main text, and its closest approaches and deflections lie within 1.5 nm of the micromagnetic values.

We evaluate the per-cell weights in the rigid-skyrmion energy $U$ of equation (4) in the main text for the reference state,

$$W_A = -e_{\mathrm{ex}} + e_{\mathrm{s}}, \qquad W_D = -e_{\mathrm{dmi}} - 2e_{\mathrm{s}}, \qquad W_{M_{\mathrm{s}}} = M_{\mathrm{s0}} V \big( B m_z + \mathbf{m} \cdot \mathbf{B}_{\mathrm{d}} \big).$$

Here, $V$ is the cell volume and $\mathbf{B}_{\mathrm{d}}$ the demagnetizing field. The term $e_{\mathrm{ex}}$ assigns half of each exchange bond energy $2A_0(1 - \mathbf{m}_i \cdot \mathbf{m}_j)V/c^2$ to each of its two cells, for cell spacing $c$, and $e_{\mathrm{dmi}}$ does the same for each bulk Dzyaloshinskii–Moriya bond. The term $e_{\mathrm{s}} = -D_0^2(1 - m_z^2)V/(4A_0)$ is the energy that the mumax+ boundary condition for the bulk Dzyaloshinskii–Moriya interaction adds at the two film surfaces, which equation (1) in the main text omits.

For the reduced-$M_{\mathrm{s}}$ point defect of Fig. 1c at the skyrmion center, the Zeeman part of $U$ is $-145$ meV and the demagnetization part is $+80$ meV, so the demagnetization energy offsets about half of the Zeeman gain.

To compare the two energies, we added one defect at the center of the fixed skyrmion texture and compared $U$ with the full mumax+ energy change. For point defects at mid-depth and for defects that extend through the film thickness, the agreement holds for all three parameters and remains within about 5% down to 280 mT for energies above 10 meV. For simulations involving the defect landscape, we compared $U$ with the mumax+ energy of the translated, unrelaxed texture in

the disordered film. With all three parameters reduced, the root-mean-square difference between the two energies is 3.4% of the standard deviation of $U$.

To compare trajectories, we drove the skyrmion past a defect at a constant $F = 2\,\mathrm{pN}$, both in micromagnetics and in the rigid-skyrmion model with $\mathcal{D}/G = 1.37$ from the calibration described in Supplementary Note 6. We refer to the straight trajectory without a defect as the free path. The skyrmion starts 70 nm upstream of the defect along its free path, which passes the defect at a distance of 22 nm at mid-depth, or through its center for the head-on reduced-$D$ run. We count the skyrmion as captured when it comes to rest within 20 nm of the defect, moving less than 1 nm in 20 ns, and as passed when it is 100 nm beyond the defect along its free path.

For the defect-density dependence in Fig. 4c of the main text, we integrated the Thiele equation, equation (5) in the main text, with the force staircase of the micromagnetic runs. These runs use $\mathcal{D}/G = 1.39$, computed from the relaxed texture before the driven calibration, about 1% above the calibrated value. With the same staircase, the median $F_c$ of the micromagnetic runs over four defect configurations is 4.9 pN at $n_{\mathrm{d}}^0$ and 3.6 pN at $0.5n_{\mathrm{d}}^0$, against 4.2 and 3.2 pN in the rigid-skyrmion model. The exponent in $F_c \propto n_{\mathrm{d}}^{0.36}$ is the slope of a least-squares line through $(\ln n_{\mathrm{d}}, \ln F_c)$ for the medians at $n_{\mathrm{d}}/n_{\mathrm{d}}^0 = 0.25$, 0.5, 1 and 2.

## Supplementary Note 2: Depinning current density from another threshold definition and at other fields

To test whether $j_c^*$ depends on how the threshold is defined, we also extracted a threshold with the three-function method of Littlehales et al. [1]. We fitted $\Delta\rho_{\mathrm{THE}}(j_{\mathrm{DC}})$ with error, logistic and Gompertz functions and took, for each fit, the current density at which the tangent at the steepest point of the fit meets its baseline. We refer to the mean of the three thresholds as the fitted threshold. At $-300$ mT and $-340$ mT, the fitted threshold exceeds $j_c^*$ by 10–20% on average and shows the same two trends as $j_c^*$. It is lower at 160 K than at 120 K in S1, S2 and S3, and it is highest in S3 from 130 to 160 K, as evident in Supplementary Fig. 1.

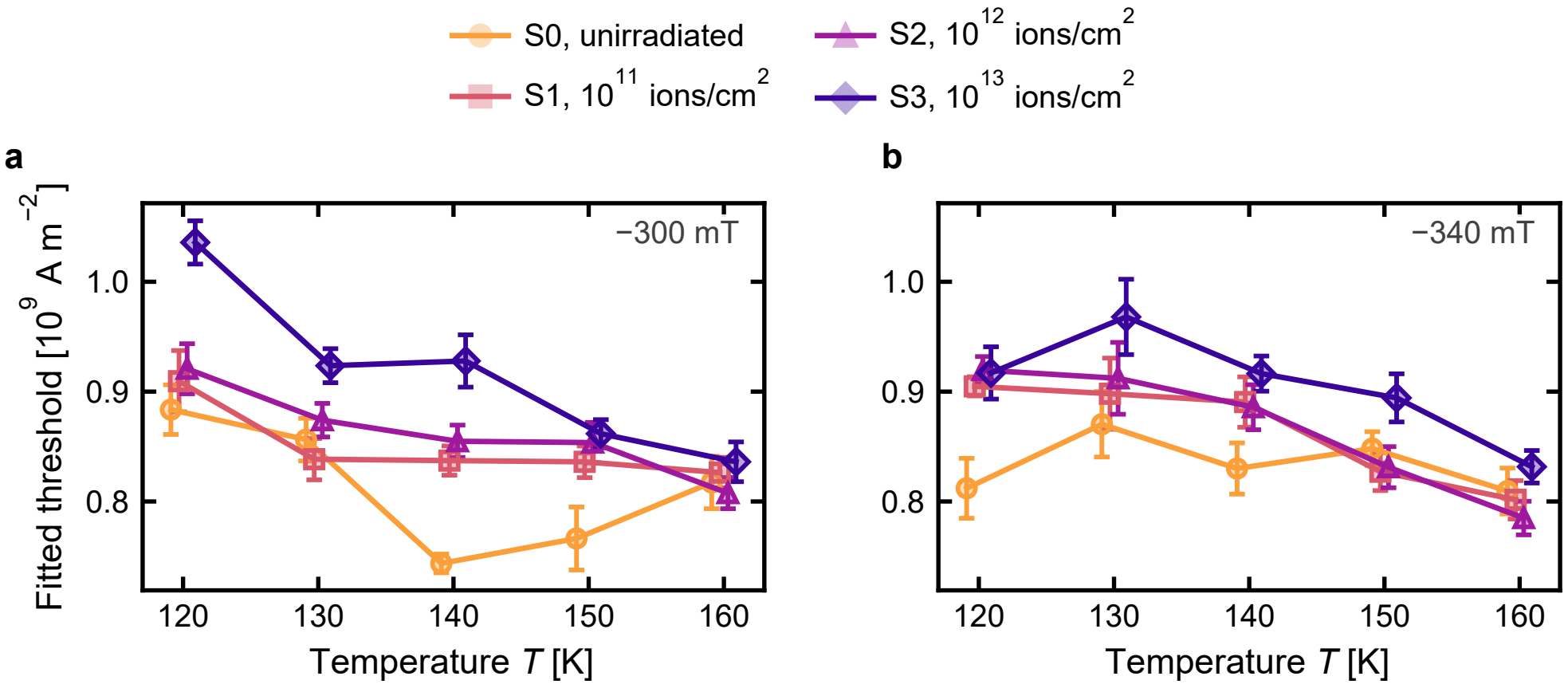



Supplementary Figure 1: **Fitted threshold against temperature.** Mean of the error-function, logistic and Gompertz thresholds at **a** $-300$ mT and **b** $-340$ mT for the four films (key). Error bars, population standard deviation of the three thresholds. Points are offset by up to 0.9 K for clarity.

To test whether the trends depend on the reference field, we computed $j_c^*$ every 10 mT from $-200$ mT to $-800$ mT. From $-200$ mT to $-460$ mT, $j_c^*$ increases with ion fluence at every tem-

perature, except for pairs of films whose values differ by about 5% or less. At stronger fields, the films are no longer ordered by fluence. The decrease of $j_c^*$ with temperature holds over a wider range: linear fits of $j_c^*$ against temperature have a negative slope in all four films at every field from $-310$ mT to $-800$ mT. For example, $j_c^*$ of S1 at 160 K lies below its value at 120 K at every field, as shown in Supplementary Fig. 2. In S0, the slope approaches zero near $-250$ mT.

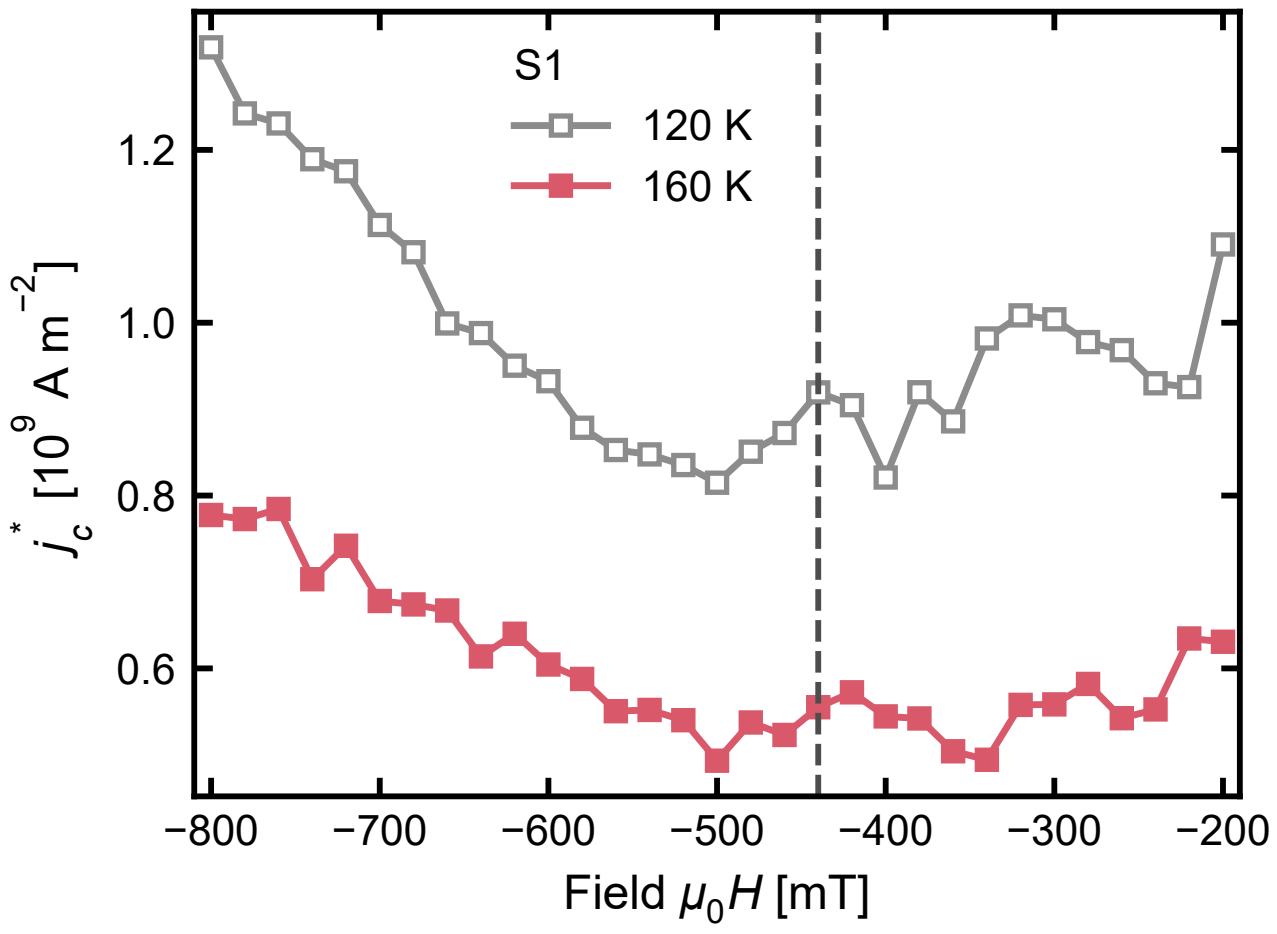


Supplementary Figure 2: **Depinning current density of S1 against field.** $j_c^*$ from the 10% threshold at 120 K (open squares) and 160 K (filled squares), drawn every 20 mT. The dashed vertical line marks $-440$ mT.

## Supplementary Note 3: Pinning barrier from the skyrmion speed

To test whether the increase of the effective pinning barrier $U$ with ion fluence is specific to the reference field, we obtained $U$ at five fields from $-250$ mT to $-440$ mT. From $-250$ mT to $-400$ mT, $U$ increases with ion fluence from S0 to S3, and this increase is largest at the weakest field, as listed in Supplementary Table 1. For example, $U$ of S3 decreases by about 40% from $-250$ mT to $-440$ mT, whereas $U$ of S0 changes by less than 10%. At $-440$ mT, the barriers of S1 and S2 agree within their uncertainties. At each field, we fitted $\ln v_{\mathrm{sk}}$ at the highest DC current density against $1/(k_{\mathrm{B}}T)$.

Supplementary Table 1: **Effective pinning barrier $U$ in meV.** Uncertainties are standard errors of the fitted slope ($n = 5$ temperatures).

| Field (mT) | S0 | S1 | S2 | S3 |
| --- | --- | --- | --- | --- |
| $-250$ | $42 \pm 2$ | $49.1 \pm 0.3$ | $61 \pm 2$ | $95 \pm 9$ |
| $-300$ | $42 \pm 2$ | $52 \pm 1$ | $59 \pm 2$ | $80 \pm 6$ |
| $-340$ | $44 \pm 2$ | $52 \pm 4$ | $56 \pm 3$ | $74 \pm 5$ |
| $-400$ | $43 \pm 1$ | $49 \pm 1$ | $51 \pm 1$ | $64 \pm 5$ |
| $-440$ | $41 \pm 1$ | $48 \pm 2$ | $46 \pm 1$ | $56 \pm 3$ |

# Supplementary Note 4: Thermal activation: kinetic Monte Carlo

To determine how the force needed to depin one skyrmion depends on temperature, we compute the steady-state drift velocity $v_{\mathrm{d}}$ of the rigid skyrmion hopping between the wells of its pinning landscape. The depinning force $F_{\mathrm{on}}$ decreases steadily with increasing temperature, with median values of 3.01, 1.91, 1.34, 0.82 and 0.53 pN at 40, 80, 120, 160 and 180 K. From 120 to 160 K, $F_{\mathrm{on}}$ falls by about 40%, comparable to the fall of the measured $j_c^*$ in all four films. Because the simulations include no temperature between 120 and 160 K, this comparison is limited to the overall decrease.

The nodes of the network are the steepest-descent basins of $U$ on the periodic 2 nm grid. Edges join neighboring basins and carry their winding number across the periodic boundaries. At each $F$, the energy $\tilde{E}_a$ of node $a$ is the local minimum of the tilted energy $\tilde{E} = U - \mathbf{F} \cdot \mathbf{R}$ reached by steepest descent inside its basin. The saddle of edge $a$–$b$ is the lowest maximum of $\tilde{E}$ along grid paths that join the two minima inside the two basins, raised where needed so that no barrier is negative. The rates of equation (6) in the main text then obey detailed balance at every $F$. Because all rates share the prefactor $\nu_0$, $v_{\mathrm{d}}$ is proportional to $\nu_0$.

We find the stationary occupations by Grassmann–Taksar–Heyman elimination [2], which remains accurate for rates spanning more than 100 orders of magnitude. The drift velocity $v_{\mathrm{d}}$ is the width of the simulated region times the net probability flux that winds across a cut perpendicular to $\mathbf{F}$. The drive acts along $+x$ or $+y$ on each of the 20 defect configurations at $n_{\mathrm{d}}^0$, and we interpolate $F_{\mathrm{on}}$ log-linearly in $v_{\mathrm{d}}$ on a grid of $F$. The median is taken over these 40 cases.

The well statistics in the main text use a merge tree of $U$, separate from the basin network. Each local minimum joins a deeper minimum at the lowest saddle between them, and minima less than 5 meV below this saddle are discarded. The remaining minima are wells, with an escape barrier equal to the saddle energy minus the minimum energy. The deepest well of a region escapes only to its own simulated region and is left out. At 160 K, 92% of the 520 wells in the 20 configurations at $n_{\mathrm{d}}^0$ have an escape barrier below $k_{\mathrm{B}}T \ln(\nu_0 \tau) \approx 300$ meV.

# Supplementary Note 5: Literature values of the threshold current density

To compare the measured $j_c^*$ of our films with other skyrmion hosts, we collected the threshold current densities reported for current-driven skyrmion motion in bulk crystals and thin films. Under DC or low-frequency AC current, the median threshold is about $7 \times 10^5\,\mathrm{A\,m^{-2}}$ for bulk crystals and $7 \times 10^8\,\mathrm{A\,m^{-2}}$ for thin films, by which we mean microfabricated plates, lamellae, wires, flakes and deposited films. Thin films driven by nanosecond pulses have a median of about $4 \times 10^{10}\,\mathrm{A\,m^{-2}}$.

We list the values plotted in Fig. 5 of the main text in Supplementary Table 2, numbered as in that figure. Each row gives the values one source reports for one material and for the threshold type, depinning, creep or flow, named by that source. $T_c$ is the magnetic ordering temperature reported in, or cited by, each source. Sources 4, 6, 9, 13, 14, 17 and 23 do not state a value of $T_c$. For source 4, we read $T_c$ from its phase diagram. For sources 6 and 9, we use the MnSi value of source 1 [3], for sources 13 and 14 the FeGe value of sources 11, 12 and 15 [4–6], for source 17 the value of ref. 7, and for source 23 the value of ref. 8. A room-temperature measurement without a stated temperature, and source 20, which states no temperature, are taken as 295 K.

Supplementary Table 2: **Threshold current densities for current-driven skyrmion motion.** $j$, threshold current density; $\leq$ and $\geq$, values reported only as upper or lower bounds; $^\dagger$, range includes values reported only as bounds. LTEM, Lorentz transmission electron microscopy; SANS, small-angle neutron scattering; STXM, scanning transmission X-ray microscopy; AC $\chi$, AC magnetic susceptibility; Hall, topological Hall effect.

| Source | Material | $T$ (K) | $T_c$ (K) | $T/T_c$ | $j$ ($A\,m^{-2}$) | Type | Probe |
| --- | --- | --- | --- | --- | --- | --- | --- |
| 1 [3] | MnSi | 26.8–27.4 | 29.5 | 0.91–0.93 | $8.5 \times 10^5$–$1.6 \times 10^6$ | depinning | SANS |
| 2 [9] | MnSi | 26.0–28.2 | 28.5 | 0.91–0.99 | $4.9 \times 10^5$–$1.7 \times 10^6$ | depinning | Hall |
| 3 [10] | MnSi | 22.0–26.4 | 30 | 0.73–0.88 | $2.7 \times 10^7$–$7.2 \times 10^7$ | depinning | Hall |
| 4 [11] | MnSi | 28.0–30.0 | 32 | 0.88–0.94 | $1.9 \times 10^8$–$4.3 \times 10^8$ | depinning | Hall |
| | | 28.5–30.0 | 32 | 0.89–0.94 | $3.9 \times 10^8$–$8.9 \times 10^8$ | flow | Hall |
| 5 [12] | MnSi | 28.3–29.0 | 29 | 0.98–1.00 | $1.0 \times 10^6$ | depinning | SANS |
| 6 [13] | MnSi | 28.0 | 29.5 | 0.95 | $6.0 \times 10^8$ | depinning | noise |
| | | 28.0 | 29.5 | 0.95 | $\leq 9.2 \times 10^8$ | flow | noise |
| 7 [14] | MnSi | 27.1–28.4 | 28.7 | 0.94–0.99 | $1.3 \times 10^4$–$6.2 \times 10^4$ | creep | ultrasound |
| 8 [1] | MnSi | 23.0 | 28 | 0.82 | $1.9 \times 10^8$–$5.1 \times 10^8$ | creep | Hall |
| | | 23.0 | 28 | 0.82 | $7.6 \times 10^8$–$1.1 \times 10^9$ | flow | Hall |
| 9 [15] | MnSi | 28.1 | 29.5 | 0.95 | $1.0 \times 10^5$–$7.5 \times 10^5$ | depinning | AC $\chi$ |
| 10 [16] | FeGe | 250–270 | 275 | 0.91–0.98 | $5.7 \times 10^4$–$3.9 \times 10^5$ | depinning | LTEM |
| 11 [4] | FeGe | 120–210 | 278 | 0.43–0.76 | $9.6 \times 10^8$–$1.9 \times 10^{9\dagger}$ | depinning | LTEM |
| 12 [5] | FeGe | 95 | 278 | 0.34 | $2.5 \times 10^{10}$–$4.0 \times 10^{10}$ | depinning | LTEM |
| 13 [17] | FeGe | 95 | 278 | 0.34 | $3.7 \times 10^{10}$–$7.9 \times 10^{10}$ | depinning | LTEM |
| | | 95 | 278 | 0.34 | $4.4 \times 10^{10}$ | flow | LTEM |
| 14 [18] | FeGe | 95–250 | 278 | 0.34–0.90 | $3.5 \times 10^{10}$–$1.7 \times 10^{11}$ | depinning | LTEM |
| 15 [6] | FeGe | 150 | 278 | 0.54 | $1.0 \times 10^9$ | depinning | LTEM |
| 16 [19] | $Co_9Zn_9Mn_2$ | 295 | 396 | 0.74 | $2.5 \times 10^{10}$ | creep | LTEM |
| | | 295 | 396 | 0.74 | $3.0 \times 10^{10}$–$1.1 \times 10^{11}$ | flow | LTEM |
| 17 [20] | $Co_8Zn_{10}Mn_2$ | 295 | 370 | 0.80 | $5.0 \times 10^9$–$1.0 \times 10^{10}$ | depinning | LTEM |
| 18 [21] | $Co_{10}Zn_{10}$ | 295 | 462 | 0.64 | $8.6 \times 10^9$ | depinning | LTEM |
| 19 [22] | $La_{2-2x}Sr_{1+2x}Mn_2O_7$ | 20.0 | 100 | 0.20 | $4.4 \times 10^7$–$7.0 \times 10^7$ | depinning | LTEM |
| | | 20.0 | 100 | 0.20 | $6.0 \times 10^7$ | flow | LTEM |
| 20 [23] | $Fe_3Sn_2$ | 295 | 640 | 0.46 | $\leq 3.0 \times 10^{10}$ | depinning | LTEM |
| 21 [24] | $Fe_3Sn_2$ | 295 | 640 | 0.46 | $\geq 3.8 \times 10^{10}$ | depinning | LTEM |
| 22 [25] | $Gd_2PdSi_3$ | 2.5–5.0 | 21 | 0.12–0.24 | $4.0 \times 10^7$–$2.3 \times 10^{8\dagger}$ | creep | Hall |
| | | 2.5–5.0 | 21 | 0.12–0.24 | $2.5 \times 10^8$–$9.2 \times 10^8$ | flow | Hall |
| 23 [26] | $(Fe_{0.63}Ni_{0.3}Pd_{0.07})_3P$ | 295 | 362 | 0.81 | $4.0 \times 10^{10}$–$7.3 \times 10^{10}$ | depinning | LTEM |
| 24 [27] | $Mn_{1.4}PtSn$ | 295 | 400 | 0.74 | $3.6 \times 10^9$–$7.4 \times 10^9$ | depinning | LTEM |
| 25 [28] | $Fe_3GeTe_2$ | 100 | 200 | 0.50 | $1.4 \times 10^{11}$ | depinning | STXM |
| 26 [29] | $(Fe_{0.5}Co_{0.5})_5GeTe_2$ | 295 | 350 | 0.84 | $1.0 \times 10^{10}$–$2.1 \times 10^{10}$ | depinning | Hall |
| | | 295 | 350 | 0.84 | $4.0 \times 10^{10}$ | flow | Hall |

# Supplementary Note 6: Simulation set-up

To make the simulations reproducible, we describe here the reference skyrmion, the defect configurations and the current drive, and we test whether the reference state and the grid are adequate for the pinning energies. The relaxed reference skyrmion has a topological charge of $-1$ in every layer, and halving the cell height changes the defect energies by at most 3.2%. The parameters of all runs are listed in Supplementary Table 3 and Supplementary Table 4.

Supplementary Table 3: **Parameters of the micromagnetic simulations.**

| Quantity | Value |
| --- | --- |
| Code | mumax+ 1.2.1 [30], gyromagnetic ratio $\gamma_0 = 2.211 \times 10^5 \, \mathrm{m\,A^{-1}\,s^{-1}}$ |
| Simulated region | $252\,\mathrm{nm} \times 252\,\mathrm{nm} \times 80\,\mathrm{nm}$, periodic in the film plane, open along $z$ |
| Cell size | $2\,\mathrm{nm} \times 2\,\mathrm{nm} \times 4\,\mathrm{nm}$ |
| Applied field | 520 mT along $+z$ |
| Relaxation | $\alpha = 1$, at most 20 ns |
| Spin-transfer torque | Zhang–Li, $\xi = 0$, current along $x$ |
| Damping of driven runs | $\alpha = 0.1$; ferromagnetic-resonance value 0.0036 [31] |
| $\mathcal{D}/G$ | 1.37 from the defect-free calibration; 1.39 in the depinning runs of Fig. 4c |
| Force staircase | from 1 pN in steps of 0.2 pN while the skyrmion is pinned, that is, moves less than 0.25 nm in 5 ns |
| Depinning criterion | move of 504 nm from the last pinned position |

We performed the first-order energy, Thiele and kinetic Monte Carlo calculations with our own Python code based on NumPy [32].

The simulations apply 520 mT along $+z$, whereas the experiments use negative fields. Reversing $\mathbf{B}$ and $\mathbf{m}$ together leaves the energy of equation (1) in the main text unchanged. The simulated energetics are therefore those at $-520$ mT, with opposite signs of the topological charge $Q$ and of the skyrmion Hall angle.

Supplementary Table 4: **Parameters of the rigid-skyrmion and kinetic Monte Carlo calculations.**

| Quantity | Value |
| --- | --- |
| Energy $U$ | layer by layer, by fast Fourier transform on the 2 nm grid |
| Demagnetizing field in $U$ | single defects, mumax+ field; defect landscapes, spectral kernel corrected by a uniform field of about 17 mT |
| Pinning force | $-\nabla U$ by central differences on the 2 nm grid |
| Depinning runs of Fig. 4c | forward Euler steps of 0.01 ns; 80 runs per defect density |
| Runs past one defect, Fig. 1d–f | constant $F = 2\,\mathrm{pN}$; second-order Runge–Kutta steps of 0.02 ns |
| Kinetic Monte Carlo | steepest-descent basins of $U$ on the 2 nm grid; $F$ from 0 to 6 pN |
| Rigid lattices of Fig. 4b | periodic regions of 252, 504 and 1008 nm |

To obtain the reference state, we embedded a Bloch skyrmion with its core antiparallel to $\mathbf{B}$ in the conical state and relaxed it until neither its energy nor its core position changed between successive intervals. During every run, we computed the charge of each of the 20 layers with the Berg–Lüscher solid-angle sum [33] and ended the run, without counting it as depinned, when $|Q|$ of any layer fell outside the range from 0.5 to 1.5.

We set the side length of the simulated region, 252 nm, to three periods of the 84 nm modulation

that forms at zero field in a larger simulated region. To check whether the cell height of 4 nm resolves the skyrmion structure through the thickness, we repeated the energy calculations for a single defect with the cell height halved.

Each disordered configuration contains a number of defect centers equal to the region area times $n_{\mathrm{d}}$, rounded to an integer, at positions drawn uniformly at random. The single defects of Fig. 1c–f of the main text are untruncated Gaussians.

We set the micromagnetic drive by the force $F = G|\mathbf{u}|$, so the simulated forces do not depend on the spin polarization $P$, which enters only through the conversion $F = \kappa P j_{\mathrm{DC}}$ of the main text. To calibrate the dissipation constant of the Thiele equation, we drove the skyrmion through a defect-free film at $\alpha = 0.1$. With $\xi = 0$, the Thiele equation gives $|v_y/v_x| = \alpha \mathcal{D}/G$, and the simulated skyrmion Hall angle of $7.8^\circ$ yields $\mathcal{D}/G = 1.37$.

To determine the depinning force $F_c$, we applied the same force staircase in the micromagnetic and rigid-skyrmion runs, starting from the global minimum of $U$ of each configuration. Once the skyrmion had moved more than 60 nm from its last pinned position, we held $F$ until it was pinned again.


\end{document}